\documentclass[%
 reprint,
 superscriptaddress,
 amsmath,amssymb,
 aps,
 pra,
 floatfix
]{revtex4-2}
\usepackage{amsmath}
\usepackage{lipsum}
\DeclareMathOperator{\sinc}{sinc}
\usepackage{multirow}
\usepackage{graphicx}
\usepackage{dcolumn}
\usepackage{bm}
\usepackage[colorlinks,linkcolor=blue,citecolor = blue,urlcolor=blue]{hyperref}
\usepackage{booktabs}
\usepackage{float}
\usepackage{csquotes}
\usepackage{abraces}

\usepackage{commath}
\usepackage{ulem}
\usepackage{braket}
\usepackage{color}
\usepackage{cleveref}
\usepackage{array}
\usepackage{caption}

\usepackage{physics}

\begin{document}

\title{From Hong--Ou--Mandel Interference to Entanglement Swapping}

\author{Baghdasar Baghdasaryan}
\email{baghdasar.baghdasaryan@uni-jena.de}
\affiliation{Friedrich Schiller University Jena, Institute of Applied Physics, Abbe Center of Photonics, 07745 Jena, Germany}

\author{Ishaan Chaturvedi}
\affiliation{Friedrich Schiller University Jena, Institute of Applied Physics, Abbe Center of Photonics, 07745 Jena, Germany}

\author{Fabian Steinlechner}
\email{fabian.steinlechner@uni-jena.de}
\affiliation{Friedrich Schiller University Jena, Institute of Applied Physics, Abbe Center of Photonics, 07745 Jena, Germany}
\affiliation{Fraunhofer Institute for Applied Optics and Precision Engineering IOF, 07745 Jena, Germany}

\date{\today}

\begin{abstract}
Hong--Ou--Mandel (HOM) visibility is a standard diagnostic of two-photon interference in photonic entanglement swapping. We determine when HOM visibility suffices to predict the quality of a swapped qubit-entangled state and show how higher-order interference terms affect ancilla-assisted qudit entanglement swapping. For this, we express the established relations for qubit entanglement swapping in terms of the off-diagonal coherence $\Lambda$. In the qubit case, we show that the heralded-state fidelity, polarization-correlation visibility, and concurrence are given by $(1+\operatorname{Re}\,\Lambda)/2$, $|\operatorname{Re}\,\Lambda|$, and $|\Lambda|$, respectively. Applied to data from a continuous-wave entanglement-swapping experiment, we show that the decrease in polarization-correlation visibility with increasing coincidence window is consistent with the calculated time-resolved HOM visibility, when imperfect initial states and accidental coincidences are included. In ancilla-assisted high-dimensional qudit entanglement swapping, multi-photon interference can make the heralded fidelity depend on quantities beyond pairwise HOM visibilities. We show how higher-order moments $P_m=\operatorname{Tr}(\rho^m)$, familiar from the partial-indistinguishability formalism, enter the heralded-state fidelity.

\end{abstract}

\maketitle

\section{Introduction}

Entanglement swapping \cite{Zukowski1993,PhysRevLett.81.5932,Pan1998,Jennewein2002,Kaltenbaek2009,deRiedmatten2005,Halder2007,Sun2017,Samara2021,Davis2025} is a key operation for distributing entanglement over long distances in
quantum networks and for secure quantum communication \cite{Kimble2008,doi:10.1126/science.aam9288}. A Bell-state measurement (BSM) on one photon from each of two independent entangled pairs heralds entanglement between the two remote photons, which have never interacted.

A standard linear-optical BSM on photonic qubits relies on
two-photon interference \cite{Braunstein1995}. Distinguishability in degrees of freedom (DOFs) unresolved by the detectors, such as the photons' spectral or temporal modes, can reduce this interference
\cite{RohdeRalph2005}. Hong--Ou--Mandel (HOM) visibility
\cite{Hong1987} is a standard measure of photon indistinguishability, and it is qualitatively well understood that high HOM visibility leads to a high-fidelity remotely heralded entangled state. However, a central question is whether and how pairwise HOM visibility alone suffices to predict the properties of the remotely heralded state. For the swapped state,
the relevant figures of merit include the fidelity $F$ with a maximally entangled state, correlation visibility $V_P$, and concurrence $C$.

For two-qubit entanglement swapping, several studies have examined the links between spectral indistinguishability and remote entanglement. Humble and Grice~\cite{Humble2008} derived the heralded polarization state from the joint spectral amplitudes of two photon pair sources and expressed its concurrence in terms of a four-photon spectral overlap integral. Craddock et al.~\cite{Craddock2019} derived a relation between HOM visibility and heralded Bell-state fidelity under ideal source and measurement assumptions, while Bergerhoff et al.~\cite{Bergerhoff2026} applied this relation in an ion--ion entanglement experiment.

In Sec.~\ref{sec2}, we express these established results in
terms of the complex coherence $\Lambda$, which determines the off-diagonal elements of the heralded density matrix. We relate the joint-spectral formulation of Ref.~\cite{Humble2008} to the reduced-density-matrix description of HOM interference~\cite{Jones2023,URen2005,doi:10.1139/cjp-2023-0312,Grice2001} and show that the fidelity, polarization-correlation visibility, and concurrence are determined by $\operatorname{Re}\,\Lambda$, $\vert{}\operatorname{Re}\,\Lambda\vert{}$, and $\vert{}\Lambda\vert{}$, respectively. We identify the conditions under which they reduce to the simple expressions $C = V_P = V_{\text{HOM}}$ and $F_{\Psi^-} = (1 + V_{\mathrm{HOM}})/2$.

We apply these qubit relations to the continuous-wave (CW) entanglement-swapping experiment of Ref.~\cite{Tsujimoto2018}.
Using the time-resolved CW-interference model of Ref.~\cite{Baghdasaryan2026}, we calculate the coincidence-window dependence of the HOM visibility and its contribution to the observed reduction in polarization-correlation visibility. The model reproduces the observed decrease in correlation visibility as the coincidence window widens after including corrections for imperfect input entanglement and accidental coincidences.

Furthermore, we extend the discussion to high-dimensional entanglement swapping. In particular, we determine how higher-order moments of the density matrix $\rho$ of interfering photons, $P_m=\operatorname{Tr}(\rho^m)$, affect the heralded-state fidelity. Using these moments, we establish an HOM-based upper bound on the remote-state fidelity and derive exact fidelity expressions for ideal high-dimensional
analyzers inspired by Refs.~\cite{Bharos2025,Baghdasaryan2025}.

\section{Qubit entanglement swapping}\label{sec2}
\subsection{HOM visibility}
Standard qubit swapping begins with independent Bell pairs, $\ket{\Phi^+}_{12}\otimes\ket{\Phi^+}_{34}$. Photons 1 and 4 stay remote, while photons 2 and 3 enter the BSM. We use horizontal ($H$) and vertical ($V$) polarization as the logical DOF and treat frequency as the unresolved DOF. The operator $a^\dagger_{kH}(\omega)$ creates an $H$-polarized photon at angular frequency $\omega$ in spatial mode $k$, and $\ket{\mathrm{vac}}$ denotes the vacuum. With $(k,l)=(1,2)$ or $(3,4)$, we write \cite{Grice1997,URen2005}
\begin{align}
\ket{\Phi^+}_{kl}=& \frac{1}{\sqrt{2}}
\iint d\omega\,d\omega'\,J_{kl}(\omega,\omega')\nonumber\\&\bigg[a^\dagger_{kH}(\omega)a^\dagger_{lH}(\omega')
+
a^\dagger_{kV}(\omega)a^\dagger_{lV}(\omega')
\bigg] \ket{\mathrm{vac}},\label{pol}
\end{align}
where $J_{kl}(\omega,\omega')$ is the normalized joint spectral amplitude (JSA),
$\iint d\omega\,d\omega'|J_{kl}(\omega,\omega')|^2=1$. Equation \eqref{pol} describes an ideal polarization Bell state with a common normalized JSA for the $\ket{HH}$ and $\ket{VV}$ components, so that polarization and frequency are separable.

The quality of the heralded state depends on both the initial polarization entanglement of each source and the indistinguishability of the photons at the BSM. If the frequency DOF is not resolved at the BSM, it can carry distinguishing information and degrade the entanglement of the swapped state. HOM visibility is the usual diagnostic of this indistinguishability. It is defined from the coincidence probability at zero relative delay, $\mathcal{P}_0$, and the noninterfering reference probability at large delay, $\mathcal{P}_{\text{ref}}$, via $V_{\mathrm{HOM}} = 1 - \mathcal{P}_0/\mathcal{P}_{\text{ref}}$.

To evaluate the HOM visibility, we consider photons $2$ and $3$ prepared in identical polarizations. We assume that all DOFs other than frequency are matched. For ideal two-photon sources without higher-order emission and for frequency-insensitive, time-integrated detection, the HOM visibility reduces to the expression \cite{doi:10.1139/cjp-2023-0312,Jones2023}:
\begin{equation*}
V_{\mathrm{HOM}}=\iint d\omega\,d\omega'\rho_{r,2}(\omega,\omega')\,\rho_{r,3}(\omega',\omega)=\operatorname{Tr}(\rho_{r,2}\,\rho_{r,3}),
\end{equation*}
where $\rho_{r,2}$ and $\rho_{r,3}$ are the normalized reduced spectral density matrices of the interfering photons.  We obtain these
states by tracing over the frequencies of the respective
partner photons, $1$ and $4$. Their frequency-space matrix elements are
\begin{align}
\rho_{r,2}(\omega,\omega')
&=
\int d\Omega\,
J_{12}(\Omega,\omega)
J_{12}^{*}(\Omega,\omega'),
\nonumber\\
\rho_{r,3}(\omega,\omega')
&=
\int d\Omega\,
J_{34}(\omega,\Omega)
J_{34}^{*}(\omega',\Omega).
\label{eq:reduced_spectral_states}
\end{align}
Thus, the HOM visibility is determined by the Hilbert--Schmidt overlap $\operatorname{Tr}(\rho_{r,2}\,\rho_{r,3})$ of the reduced spectral states of the two interfering photons. For identical, spectrally matched sources, $\rho_{r,2}=\rho_{r,3}=\rho$, it reduces to
\begin{equation}
V_{\mathrm{HOM}}=\operatorname{Tr}(\rho^2),
\label{eq:hom_purity}
\end{equation}
the spectral purity of the interfering photons \cite{Grice2001,URen2005}. In general, a reduced HOM visibility can arise from both single-photon mixedness and mismatch between the two reduced states. A two-photon HOM measurement alone cannot distinguish these contributions. Higher-order interference provides
one way to separate them, as demonstrated using three-
photon interference in Ref.~\cite{Jones2023}.
\subsection{Heralded-state fidelity}
We now return to the logical DOF and consider the entanglement-swapping protocol. Photons 2 and 3 interfere at a balanced beam splitter (BS). A coincidence at distinct outputs with orthogonal polarizations,
either $HV$ or $VH$, ideally heralds the singlet Bell state, $\ket{\Psi^-}$, between the remote photons 1 and 4. For frequency-insensitive, time-integrated
detection, conditioning on this event and  tracing over the unresolved modes gives the remote polarization state \cite{Humble2008}:
\begin{align}
\rho_{14}=\frac{1}{2}\big(&
\ket{HV}\bra{HV}
+\ket{VH}\bra{VH}
\nonumber\\
&-\Lambda\,\ket{HV}\bra{VH}
-\Lambda^{*}\ket{VH}\bra{HV}
\big),
\label{eq:rho14}
\end{align}
where the notation $\ket{HV}=\ket{H}_1\ket{V}_4$ denotes two photons in spatial modes $1$ and $4$ with polarizations $H$ and $V$, respectively. 

The off-diagonal entry $\Lambda\propto\bra{HV}\rho_{14}\ket{VH}$ weights the interference between the alternatives of both photons
being transmitted and both being reflected. The magnitude $|\Lambda|$ quantifies how indistinguishable these two alternatives are. As we can see from Eq.~\eqref{eq:rho14}, perfect off-diagonal coherence, $\Lambda=1$, yields the pure singlet state $\ket{\Psi^-}$. 

For initial states in Eq.~\eqref{pol} and the ideal BSM specified above,
the magnitude of the off-diagonal coherence is determined by the spectral overlap~\cite{Humble2008},
\begin{align}
\abs{\Lambda}
={}&\int d\omega\,d\omega'\,d\omega_1\,d\omega_4\,
 J_{12}(\omega_1,\omega)J_{12}^{*}(\omega_1,\omega')
 \nonumber\\
&\qquad\times
 J_{34}(\omega',\omega_4)J_{34}^{*}(\omega,\omega_4)
 \nonumber\\
={}&\iint d\omega\,d\omega'\,
 \rho_{r,2}(\omega,\omega')\rho_{r,3}(\omega',\omega)
 \nonumber\\
={}&\operatorname{Tr}(\rho_{r,2}\,\rho_{r,3})=V_{\mathrm{HOM}},\label{offCoh}
\end{align}
where the second line of the derivation uses the reduced
spectral states in Eq.~\eqref{eq:reduced_spectral_states}.
In general, $\Lambda = |\Lambda|e^{-i\theta}$ carries any uncompensated
relative optical phase $\theta$ between the two polarization alternatives (see Sec.~\ref{CWsection}). For the target singlet state $\ket{\Psi^-}_{14}=(\ket{HV}-\ket{VH})/\sqrt{2}$, the heralded-state fidelity becomes \cite{Craddock2019,Bergerhoff2026}:
\begin{equation}
    F_{\Psi^-} = \bra{\Psi^-}\rho_{14}\ket{\Psi^-} = \frac{1+\operatorname{Re}\Lambda}{2}.\label{fidelity}
\end{equation}
\subsection{Polarization correlation visibility}\label{2c}
The state in Eq.~\eqref{eq:rho14} exhibits perfect anticorrelations
in the $H/V$ basis for any $\Lambda$. To probe the coherence, we
use the diagonal--antidiagonal basis,
\begin{equation*}
\ket{D}=\frac{\ket{H}+\ket{V}}{\sqrt{2}},
\qquad
\ket{A}=\frac{\ket{H}-\ket{V}}{\sqrt{2}}.
\end{equation*}
In this basis, the joint detection probabilities are
$\mathcal{P}_{XY}=\operatorname{Tr}(\rho_{14}\ket{XY}\bra{XY})$,
with $X,Y\in\{D,A\}$. Equation~\eqref{eq:rho14} gives:
\begin{align*}
\mathcal{P}_{DD}=\mathcal{P}_{AA}
&=\frac{1-\operatorname{Re}\Lambda}{4},
\nonumber\\
\mathcal{P}_{DA}=\mathcal{P}_{AD}
&=\frac{1+\operatorname{Re}\Lambda}{4}.
\end{align*}
The polarization-correlation visibility is then defined as the contrast between the anticorrelated and correlated detection outcomes:
\begin{equation}
V_P
=
\frac{\left|\mathcal{P}_{DA}-\mathcal{P}_{DD}\right|}
     {\mathcal{P}_{DA}+\mathcal{P}_{DD}}\label{corrVis2}
\end{equation}
For the fully incoherent mixture, all four $D/A$ probabilities equal $1/4$, so the
visibility vanishes, $V_P=0$. For an ideal Bell state, $\mathcal{P}_{DD}=0$ and $\mathcal{P}_{DA}=1/2$,  which gives unit visibility. Substituting $\mathcal{P}_{DA}$ and $\mathcal{P}_{DD}$ into
Eq.~\eqref{corrVis2} gives:
\begin{equation}
V_P=\left|\operatorname{Re}\Lambda\right|.\label{corrVis3}
\end{equation}
The same expression holds in the right/left circular basis,
$\ket{R,L}=(\ket H\pm i\ket V)/\sqrt2$, with
$V_P=|\mathcal{P}_{RL}-\mathcal{P}_{RR}|/(\mathcal{P}_{RL}+\mathcal{P}_{RR})$.
\subsection{Concurrence and equivalence of the qubit metrics}
Another commonly used measure of two-qubit entanglement is the concurrence. For a two-qubit state, the concurrence is defined as \cite{Wootters1998,Humble2008}
\begin{equation*}
C
=
\max\left\{
0,\epsilon_1-\epsilon_2-\epsilon_3-\epsilon_4
\right\},
\end{equation*}
where the $\epsilon_i$ are the square roots of the eigenvalues of $r=\rho_{14}
(\sigma_y\otimes\sigma_y)
\rho_{14}^{*}
(\sigma_y\otimes\sigma_y)$
in decreasing order. Here, $\sigma_y$ is the Pauli y operator. In the $H/V$ basis, the matrix representation of Eq.~\eqref{eq:rho14} is
\begin{equation}
\rho_{14}=\frac{1}{2}
\begin{pmatrix}
0&0&0&0\\
0&1&-\Lambda&0\\
0&-\Lambda^{*}&1&0\\
0&0&0&0
\end{pmatrix}.
\label{eq:rho14_matrix}
\end{equation}
Hermiticity requires conjugate off-diagonal entries, while
positivity imposes $|\Lambda|\leq1$.

The spin-flip operation exchanges \(\ket{HV}\) and \(\ket{VH}\).
Consequently, the state in Eq.~\eqref{eq:rho14_matrix} is invariant
under this operation, $(\sigma_y\otimes\sigma_y)
\rho_{14}^{*}
(\sigma_y\otimes\sigma_y)
=
\rho_{14},$ and \(r=\rho_{14}^{\,2}\). It follows that
\begin{equation*}
\epsilon_1=\frac{1+|\Lambda|}{2},
\qquad
\epsilon_2=\frac{1-|\Lambda|}{2},
\qquad
\epsilon_3=\epsilon_4=0.
\end{equation*}
Substituting these values into the definition of concurrence gives $C=|\Lambda|$. The concurrence is thus determined by the magnitude of the same off-diagonal coherence that governs the HOM interference. 

The three metrics depend on different aspects of the same off-diagonal coherence $\Lambda$. With the logical–
frequency factorization in Eq.~\eqref{pol} and no additional relative phase between the two BSM alternatives ( $\Lambda = |\Lambda|e^{-i\theta}$ with $\theta=0$), the off-diagonal coherence $\Lambda$ in Eq.~\eqref{eq:rho14} is real and non-negative and equals the two-photon HOM visibility, $\Lambda
=|\Lambda|=\operatorname{Re}\Lambda=V_{\mathrm{HOM}}$. Consequently,
\begin{equation*}
C=V_P=V_{\mathrm{HOM}},
\qquad
F_{\Psi^-}
=
\frac{1+V_{\mathrm{HOM}}}{2}.
\end{equation*}
In experiments,
however, imperfect preparation of the input Bell states,
polarization-independent incoherent background, and other experimental
imperfections can further modify the heralded state. Consequently, the HOM visibility need not equal the remote-state concurrence or polarization-correlation visibility. For more detailed component-level treatments of
these imperfections, see
Refs.~\cite{Kirby2016,BassoBasset2019,Zopf2019,BassoBasset2021,
Baghdasaryan2026}.
\section{Analysis of a CW
entanglement swapping experiment}\label{CWsection}
As an example, we consider the entanglement swapping protocol in the continuous-wave (CW) regime. In the CW regime, entangled
photon pairs are emitted at random times at a steady rate. Temporal indistinguishability of the photons interfering at the BSM is therefore enforced through time-resolved postselection: coincidence events are accepted only within a sufficiently narrow time window $\tau_w$ compared with the photon coherence time $T_c$ \cite{Legero2003,PhysRevLett.93.070503,Halder2007,Halder_2008,Tsujimoto2017,Tsujimoto2018,Baghdasaryan2026,sabine}. Reducing $\tau_w$ tightens this temporal postselection and can thereby increase the interference visibility.

Tsujimoto et al.~\cite{Tsujimoto2018} demonstrated polarization-entanglement swapping in this CW regime and measured the polarization-correlation visibility of the swapped state as a function of the coincidence-window width. They observed that the visibility decreased as $\tau_w$ increased. 

For ideal polarization inputs and an aligned relative phase, the relation in Sec.~\ref{2c} for $V_P$ also holds for finite coincidence windows. This gives $V_P(\tau_w)=V_{\mathrm{HOM}}(\tau_w)$, where $V_{\mathrm{HOM}}(\tau_w)$ is the fourfold HOM visibility calculated in Appendix~\ref{app:cw_finite_window}. To compare with the experimental data, we also account for imperfect input states and accidental coincidences.

Tsujimoto et al.~\cite{Tsujimoto2018} investigated the detrimental effects of stray photons and multiple-pair generation via SPDC on the polarization-correlation visibility of the swapped state, assuming that the photons undergoing interference are in a single mode and are perfectly temporally matched. We denote the corresponding visibility-reduction factor by $\eta(\tau_w)\leq1$ and use numerical values supplied by the authors of Ref.~\cite{Tsujimoto2018}. This reduction factor $\eta$ is window-dependent, since a wider coincidence window admits more accidental detections, including photons from additional pair emissions. Once the window covers most of the herald-correlated signal, widening it further increases the relative background contribution and thus reduces $\eta(\tau_w)$.

The authors of Ref.~\cite{Tsujimoto2018} discussed that the local relative phase in the swapped state can cause a difference between predicted and measured polarization-correlation visibilities. In particular, for the density matrix reconstructed at $\tau_w=80\,\mathrm{ps}$, the fidelity with $\ket{\Psi_\theta^-}=(\ket{HV}-e^{i\theta}\ket{VH})/\sqrt{2}$ is maximal at $\theta_{\mathrm{opt}}=-0.62\,\mathrm{rad}$. We will include this phase in our calculation of the polarization-correlation visibilities. For that, we assume that the phase is frequency independent and takes the same value for all coincidence windows studied. Including this relative phase in Eq.~\eqref{eq:rho14}, we obtain the heralded state
\begin{align*}
\rho_{14}(\tau_w)=\frac{1}{2}\big(&\ket{HV}\bra{HV}
+\ket{VH}\bra{VH}
\nonumber\\
&
-|\Lambda(\tau_w)|e^{-i\theta_{\mathrm{opt}}}\ket{HV}\bra{VH}\nonumber\\
&-
|\Lambda(\tau_w)|e^{i\theta_{\mathrm{opt}}}\ket{VH}\bra{HV}\big),
\end{align*}
where we have written the off-diagonal coherence as
$\Lambda(\tau_w)=|\Lambda(\tau_w)|e^{-i\theta_{\mathrm{opt}}}$. The full
measured state can also contain populations and noise contributions
outside the model described by $\rho_{14}(\tau_w)$. Following
Eq.~\eqref{corrVis3}, the polarization-correlation visibility becomes
$|\operatorname{Re}\Lambda(\tau_w)| = |\Lambda(\tau_w)|\,|\cos\theta_{\mathrm{opt}}| = V_{\mathrm{HOM}}(\tau_w)|\cos\theta_{\mathrm{opt}}|$.

We also assume that the logical-state imperfections
and accidental background described by $\eta(\tau_w)$ act independently of the temporal off-diagonal coherence. In
particular, the accidental background contributes equally
to the correlated and anticorrelated outcomes $DD/DA$. Under this assumption, the model gives the fixed-basis visibility
\begin{equation}
V_P(\tau_w)
=\eta(\tau_w)\,V_{\mathrm{HOM}}(\tau_w)|\cos\theta_{\mathrm{opt}}|.\label{corrVis}
\end{equation}

Since the quantities $\eta(\tau_w)$ and $\theta_{\mathrm{opt}}$ are taken from the characterization reported in Ref.~\cite{Tsujimoto2018}, the only remaining quantity to be calculated is the time-resolved HOM visibility $V_{\mathrm{HOM}}(\tau_w)$. We evaluate it using the CW-interference model of Ref.~\cite{Baghdasaryan2026} with three experimental inputs: the finite coincidence window $\tau_w$, a detector timing jitter of $85\,\mathrm{ps}$ FWHM per detector, and the photon coherence functions. We use effective rectangular joint spectral amplitudes with widths
chosen to reproduce the measured intrinsic two-photon
coherence-time FWHMs of \(231\,\mathrm{ps}\) and \(183\,\mathrm{ps}\) (for more details see Appendix \ref{app:cw_finite_window}).

Figure \ref{fig11} shows the dependence of the polarization correlation visibility $V_P$ on the coincidence window $\tau_w$. The black triangles show the data from Ref. \cite{Tsujimoto2018} measured in the $D/A$ basis, while the dashed cyan curve represents the calculated quantity $V_{\mathrm{HOM}}(\tau_w)|\cos\theta_{\mathrm{opt}}|$. The red solid curve depicts the full theoretical calculation of $V_P$ via Eq. \eqref{corrVis}. The full prediction for $V_P(\tau_w)$ agrees well with the data. These results confirm that the HOM visibility serves as a quantitative indicator of the quality of the entanglement-swapping operation.

\begin{figure}
\includegraphics[width=.47\textwidth]{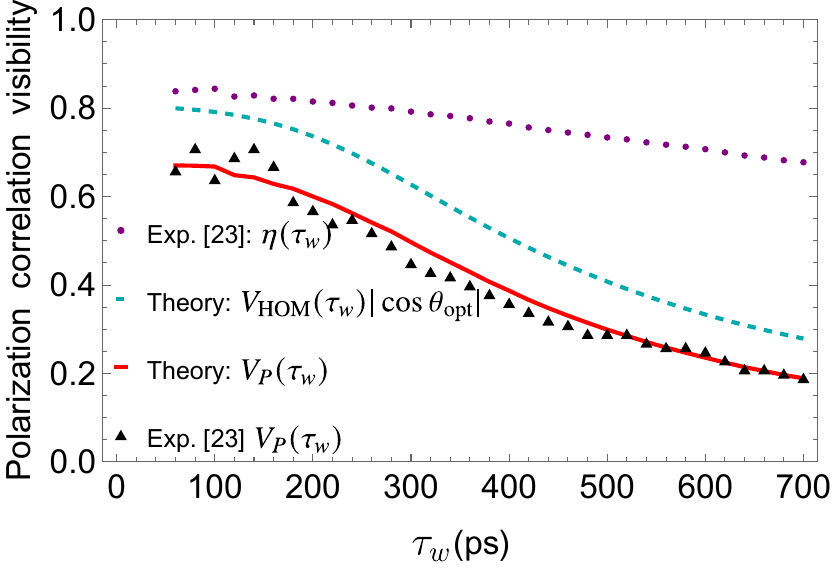}
\caption{Polarization correlation visibility as a function of the coincidence-window width $\tau_w$. Black triangles denote the experimental polarization correlation visibility in the $D/A$ basis, while purple dots indicate the reduction factor $\eta(\tau_w)$, using numerical values supplied by the authors of Ref.~\cite{Tsujimoto2018}. Theoretical predictions are shown: cyan dashed curve for $V_{\mathrm{HOM}}(\tau_w)|\cos\theta_{\mathrm{opt}}|$ and red solid curve for the full expression $V_P(\tau_w)
=\eta(\tau_w)\,V_{\mathrm{HOM}}(\tau_w)|\cos\theta_{\mathrm{opt}}|$.}\label{fig11}
\end{figure}

\section{High-dimensional entanglement swapping}
\subsection{Remote-state fidelity and higher-order moments}

To examine what pairwise HOM visibility can tell us in higher dimensions, we generalize the fidelity relation
in Eq.~\eqref{fidelity} to
high-dimensional entanglement swapping. For two qudits, passive linear optics and photodetection alone cannot realize even a single $d$-dimensional Bell-state projection for $d>2$ \cite{Calsamiglia2002}. High-dimensional teleportation experiments and recently proposed entanglement-swapping analyzers therefore employ additional photonic resources
\cite{Luo2019,Hu2020,Bharos2025,Baghdasaryan2025}. Even for qubits, ancillary photons are known to boost linear-optical Bell measurements beyond the passive limit \cite{Grice2011,Ewert2014}. We first derive a general expression for the heralded-state fidelity that applies without specifying the analyzer architecture.


As in the qubit protocol, we consider a selected BSM outcome that ideally heralds a maximally entangled $d$-dimensional state between the remote systems. In the limit of perfect indistinguishability, the corresponding target state is
\begin{equation}
\ket{\Psi_{\mathrm{tar}}}
=
\frac{1}{\sqrt{d}}
\sum_{\mu=1}^{d}
\alpha_\mu\ket{u_\mu},
\qquad
|\alpha_\mu|=1,
\label{eq:d_target}
\end{equation}
where $\ket{u_\mu} \equiv \ket{e_\mu}_1\otimes\ket{f_\mu}_4$ denotes a joint logical state of the remote photons. The states $\{\ket{e_\mu}\}$ and $\{\ket{f_\mu}\}$ form orthonormal sets for photons $1$ and $4$, $\langle e_\mu|e_\nu\rangle = \langle f_\mu|f_\nu\rangle = \delta_{\mu\nu}.$ The coefficients $\alpha_\mu$, with $|\alpha_\mu|=1$, account
for the relative phases of the target-state components.

Tracing over an unresolved frequency DOF generally
reduces the coherences between the logical encoding DOF
and leaves the heralded remote state mixed. Generalizing Eq.~\eqref{eq:rho14}, we assume that the remote state contains only the $d$ target components $\ket{u_\mu}$, each with population $1/d$. The unresolved DOFs then enter through the off-diagonal coherence factors:
\begin{equation}
\rho_d
=
\frac{1}{d}
\sum_{\mu,\nu=1}^{d}
\alpha_\mu\,
\alpha_\nu^{*}\,
\Lambda_{\mu\nu}
|u_\mu\rangle
\langle u_\nu|.
\label{eq:general_reduced_logical_state}
\end{equation}
The coherence matrix $\boldsymbol{\Lambda}=(\Lambda_{\mu\nu})$ is positive semidefinite and therefore Hermitian. The factors $\Lambda_{\mu\nu}$ quantify the coherence that remains between the logical components $\ket{u_\mu}$ and $\ket{u_\nu}$ after tracing over the unresolved DOFs. 

In the qubit protocol, the same successful detection event can result from two alternatives: both analyzer photons are transmitted, or both are reflected at the BS. In $d$ dimensions, the target state contains $d$ logical components, and the reduced density matrix can therefore contain several distinct off-diagonal coherences. The $d\times d$ coherence matrix $\boldsymbol{\Lambda}$ has
$d(d-1)$ off-diagonal entries, related in pairs by
$\Lambda_{\nu\mu}=\Lambda_{\mu\nu}^{*}$. This yields up to $d(d-1)/2$ independent coherence factors $\Lambda_{\mu\nu}$. Furthermore, the diagonal terms evaluate exactly to unity, $\Lambda_{\mu\mu}=1$, due to the assumption of equal populations $1/d$.

Within this equal-population model, the fidelity follows from Eqs.~\eqref{eq:d_target} and
\eqref{eq:general_reduced_logical_state} as
\begin{equation}
    F_d
    =
    \frac{1}{d^2}
    \left[
        d
        +
        2\sum_{\mu<\nu}
        \operatorname{Re}\Lambda_{\mu\nu}
    \right].
    \label{eq:fidelity_gram}
\end{equation}
Equation~\eqref{eq:fidelity_gram} is independent of the specific analyzer architecture, whereas the individual factors $\Lambda_{\mu\nu}$ depend on the multiphoton interference process. Section \ref{exactFid}  gives
explicit expressions for $\Lambda_{\mu\nu}$  in two examples.

\subsection{HOM-only fidelity bound for ancilla-assisted analyzers}
\begin{figure}
\includegraphics[width=.47\textwidth]{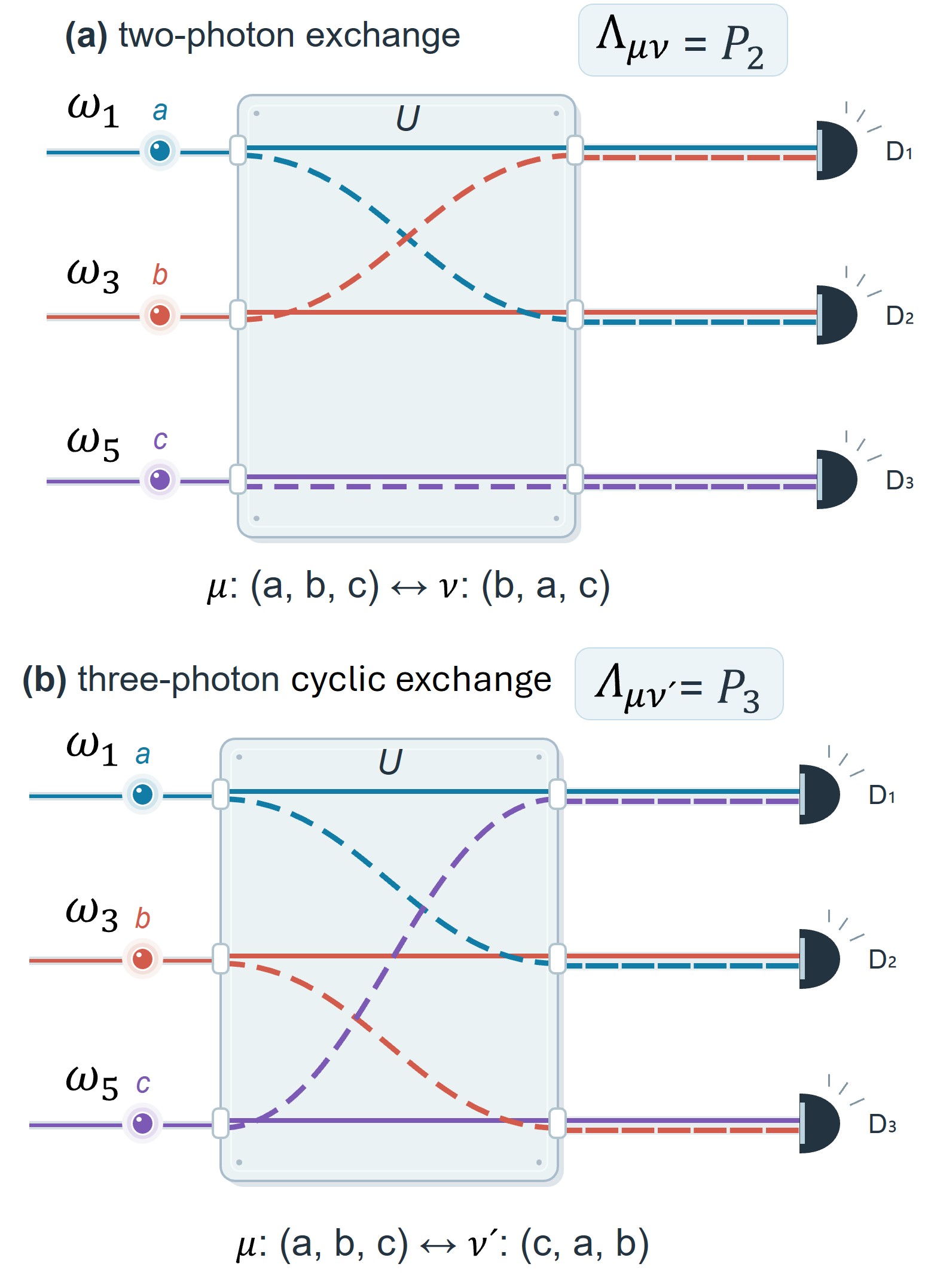}
\caption{Schematic illustration of two- and three-photon exchange coherences. Three photons, one from each of three independent identical biphoton sources, enter the spatial modes $a,b,c$ of an ideal interferometer $U$.
The solid lines define the reference assignment
$\mu=(a,b,c)$, in which the input photons are assigned to detectors
$D_1,D_2,D_3$ in their original order. The dashed lines represent
alternative assignments leading to the same detection pattern. The frequency labels denote integration variables, as in
Eq.~\eqref{threeInt}, rather than fixed frequencies.
(a) Exchanging two assignments gives $\nu=(b,a,c)$ and
$\Lambda_{\mu\nu}=P_2$, where the third photon is unchanged.
(b) A three-photon cyclic exchange gives
$\nu'=(c,a,b)$ and $\Lambda_{\mu\nu'}=P_3$.}
\label{fig:exchange_moments}
\end{figure}

We now restrict our discussion to linear-optical analyzers in which ancillary photons participate in the multiphoton interference. To illustrate the physical meaning of $\Lambda_{\mu\nu}$ beyond two-photon interference, we consider three independent biphoton sources with the same normalized spectral amplitude $J$. Before the interferometer, the joint spectral amplitude factorizes as $S_\mu(\boldsymbol{\omega})
=
J(\omega_1,\omega_2)
J(\omega_3,\omega_4)
J(\omega_5,\omega_6)$ 
with $\boldsymbol{\omega}=(\omega_1,\ldots,\omega_6)$. We label this reference ordering $\mu$. Just as a single BS creates transmitted and reflected alternatives in the standard two-dimensional protocol, a larger interferometric network generates multiple alternatives that yield the same detection pattern. The quantum coherence between any two such alternatives, $\mu$ and $\nu$, is quantified by the overlap of their unresolved spectral states,
\begin{equation*}
\Lambda_{\mu\nu}
=
\int d\boldsymbol{\omega}\,
S_\mu(\boldsymbol{\omega})
S_\nu^*(\boldsymbol{\omega}),
\end{equation*}
where $d\boldsymbol{\omega} = d\omega_1\cdots d\omega_6$ denotes the integration over all relevant frequency modes. 

We first consider two alternatives, $\mu$ and $\nu$, whose photon assignments differ only by exchanging the interfering
photons from the first two sources (see Fig. \ref{fig:exchange_moments} (a)). The resulting off-diagonal coherence between these two alternatives is given by their spectral overlap integral:
\begin{align*}
\Lambda_{\mu\nu}
=
\int d\boldsymbol{\omega}\,
&
J(\omega_1,\omega_2)
J(\omega_3,\omega_4)
J(\omega_5,\omega_6)
\nonumber\\
&\times
J^{*}(\omega_3,\omega_2)
J^{*}(\omega_1,\omega_4)
J^{*}(\omega_5,\omega_6).
\end{align*}
The third source appears identically in both alternatives and therefore contributes only through its normalization,
\begin{equation*}
\int d\omega_5\,d\omega_6\,
\left|J(\omega_5,\omega_6)\right|^2
=
1.
\end{equation*}
Using the definition of the reduced single-photon spectral state \eqref{eq:reduced_spectral_states}, the remaining integrations give 
\begin{equation*}
\Lambda_{\mu\nu}
=
\int d\omega_1\,d\omega_3\,
\rho(\omega_1,\omega_3)
\rho(\omega_3,\omega_1),
\end{equation*}
which is the two-source exchange overlap for HOM interference in Eq. \eqref{eq:hom_purity}.

We next consider an alternative $\nu'$ whose photon assignment differs from the reference $\mu$ by a cyclic permutation involving all three sources
$\omega_1\to\omega_3\to\omega_5\to\omega_1$ (see Fig. \ref{fig:exchange_moments} (b)). In other words, the assignment associated with $\omega_1$ is replaced by that of $\omega_3$, that of $\omega_3$ by $\omega_5$, and that of $\omega_5$ by $\omega_1$, thereby forming a closed cycle. For this cyclic permutation, the spectral
overlap is
\begin{align*}
\Lambda_{\mu\nu'}
=
\int d\boldsymbol{\omega}\,
&
J(\omega_1,\omega_2)
J(\omega_3,\omega_4)
J(\omega_5,\omega_6)
\nonumber\\
&\times
J^{*}(\omega_3,\omega_2)
J^{*}(\omega_5,\omega_4)
J^{*}(\omega_1,\omega_6).
\end{align*}
Integrating over the unmeasured frequencies, $\omega_2$, $\omega_4$, and $\omega_6$, gives the integral of a product of three single-photon density kernels:
\begin{equation}
\Lambda_{\mu\nu'}
=
\iiint
d\omega_1\,d\omega_3\,d\omega_5\,
\rho(\omega_1,\omega_3)
\rho(\omega_3,\omega_5)
\rho(\omega_5,\omega_1)\label{threeInt}
\end{equation}

To interpret this coherence term, we expand the reduced single-photon state in its orthonormal eigenmodes,
\begin{equation}
\rho
=
\sum_n\lambda_n
\ket{\phi_n}\bra{\phi_n},
\label{eq:rho_eigenmodes}
\end{equation}
where the eigenvalues $\lambda_n$ correspond to the squared
Schmidt coefficients of the pure biphoton state \cite{computing,PhysRevA.102.052412}. Substituting the eigenbasis decomposition of Eq.~\eqref{eq:rho_eigenmodes} into Eq.~\eqref{threeInt} gives the third-order cyclic moment:
\begin{equation*}
\Lambda_{\mu\nu'}
=
\sum_n\lambda_n^3 =
\operatorname{Tr}(\rho^3).
\end{equation*}
Previous work has related the performance of sequential entanglement-swapping and fusion operations to these higher Schmidt moments \cite{Humble2008}.

More generally, assume that identical sources generate
photon pairs independently and that every photon entering the interferometer has the same reduced density
matrix for the unresolved DOF. When tracing over the unresolved DOF connects $m$ copies of this state in a closed cycle, the resulting overlap is
\begin{align}
P_m
&=
\int d\omega_1\cdots d\omega_m\,
\rho(\omega_1,\omega_2)
\rho(\omega_2,\omega_3)
\cdots
\rho(\omega_m,\omega_1)
\nonumber\\
&=\sum_n\lambda_n^m=
\operatorname{Tr}(\rho^m).\label{high}
\end{align}
$P_m$ is the probability that $m$ independent, identically prepared photons occupy the same eigenmode. Note that this closed-loop structure of $P_m$ is related to the reduced-state representation of the multiphoton partial-indistinguishability formalism
\cite{Shchesnovich2015,Tichy2015,Menssen2017,ShchesnovichBezerra2018,Jones2020,Pont2022,Jones2023}. To make this more explicit, we consider the example of Fig. \ref{fig:exchange_moments}. We assume that the three photons are independent and have the same state, $\rho_A$ or $\rho_B$, respectively. Their eigenmode occupation probabilities are $(1/2,1/2,0)$ and $(2/3,1/6,1/6)$. Both preparations give $P_{2,A}=P_{2,B}=0.5$, but their third moments are
$P_{3,A}=0.25$ and $P_{3,B}\approx0.306$, respectively.
The equal $P_2$ values indicate that any given pair of photons has the same probability of occupying a common eigenmode in both preparations. The higher $P_{3,B}$ value for $\rho_B$ means that all three photons are more likely to occupy a common eigenmode in that preparation.

We now derive an upper bound on the remote-state
fidelity using these higher-order moments. Because the eigenvalues of the reduced density matrix represent classical probabilities ($0 \leq \lambda_n \leq 1$), their powers are non-increasing with the exponent ($\lambda_n^m \leq \lambda_n^2$ for any $m \geq 2$). Consequently, the purity bounds every higher-order cyclic moment from above:
\begin{equation*}
P_m
=
\operatorname{Tr}(\rho^m)\leq \operatorname{Tr}(\rho^2)=P_2.
\end{equation*}

If each target component
$\ket{u_\mu}$ arises from a single photon-to-detector assignment, each off-diagonal overlap reduces to a product of moments
$P_m$ with at least one factor $m\geq 2$, since distinct components $\mu\neq\nu$ must exchange at least one primary photon
(Appendices~\ref{app:general_frequency_matching} and
\ref{app:independent_ancillas}). Since $P_m\leq P_2$ for $m\geq 2$ and
all other factors are at most unity, we obtain
\begin{equation*}
\operatorname{Re}\Lambda_{\mu\nu}
\leq
|\Lambda_{\mu\nu}|
\leq
P_2\qquad \mu\neq\nu.
\end{equation*}

For independent, identically prepared photons, the second-order moment equals the two-photon HOM visibility, $P_2=V_{\mathrm{HOM}}$. Equation~\eqref{eq:fidelity_gram} contains $d(d-1)/2$ independent off-diagonal coherence pairs. Bounding the real part of each coherence by $V_{\mathrm{HOM}}$ therefore yields
\begin{equation}
    F_d
    \leq
    \frac{1+(d-1)V_{\mathrm{HOM}}}{d}.\label{bound}
\end{equation}
This bound assumes exchange-symmetric, spectrally matched sources, but does not fix a particular ancillary spectral state or photon-generation mechanism. For $d=2$, the ideal logical, phase-aligned two-source
model saturates the bound, as in Eq.~\eqref{fidelity}.

\subsection{Exact fidelities for specific ancilla-assisted analyzers}\label{exactFid}

Equation~\eqref{bound} gives an upper bound on the swapped state fidelity in terms of dimension $d$ and the pairwise HOM visibility $V_{\mathrm{HOM}}$, without specifying the analyzer in detail. In high-dimensional entanglement swapping, however, the fidelity can also depend on higher-order moments $P_m=\operatorname{Tr}(\rho^m)$. The bound can therefore be loose. To obtain the exact fidelity, we must specify the ancillary state and the logical mode assignments of the heralding event.

First, we consider the modular architecture of
Ref.~\cite{Baghdasaryan2025} for even dimension $d=2K$, which employs
two maximally entangled qudit pairs and $K-1$ ancillary logical Bell
pairs. Different pair emissions are assumed to be independent, and each pair has the same normalized, pure,
symmetric joint spectral state $\ket{J}$. The analyzer receives two reduced single-photon
density matrices from the primary pairs and $K-1$ ancillary Bell-pair states:
\begin{equation}
\mathcal R_{\mathrm{int}}^{\mathrm{pair}}
=
\rho\otimes\rho\otimes
\bigl(\ket{J}\bra{J}\bigr)^{\otimes(K-1)}.
\label{eq:mod_internal_model}
\end{equation}

To calculate the fidelity, we evaluate the spectral overlaps between different photon assignments that lead to the same detection pattern. For the specified initial state and a successful heralding event with exactly one photon detected in each logical mode, these overlaps depend only on the second- and third-order spectral moments, as derived in Appendix~\ref{app:general_frequency_matching}. The resulting fidelity is
\begin{equation}
F_d^{\mathrm{pair}}
=
\frac{1+P_2}{d}
+
\frac{d-2}{d}P_3.
\label{eq:Fd_mod_exact}
\end{equation}

The analytical result in Eq. \eqref{eq:Fd_mod_exact} is independent of the internal size or complexity of the linear-optical analyzer. One might naturally expect that a larger interferometer, comprising more beam splitters and longer optical paths, would inherently accumulate more distinguishability errors. However, its frequency-independent beam-splitter network acts on the spatial ports while preserving the logical labels and unresolved modes.

This observation is particularly relevant when comparing the modular architecture of Ref.~\cite{Baghdasaryan2025} with the quantum Fourier transform (QFT)-based architecture of Ref.~\cite{Bharos2025}. Although the two schemes employ different interferometers, they can realize the same logical input and heralded target states, with corresponding ancillary logical components. If the QFT ancilla is prepared using the same pure biphoton spectral states as in the modular scheme, the spectral overlaps and hence the heralded-state fidelity remain unchanged.

The fidelity can change substantially with the ancillary frequency state. As a concrete contrast to the pure-pair ancillas of Eq.~\eqref{eq:mod_internal_model}, we consider $d-2$ independent, identically prepared ancillary photons with unresolved state $\rho$~\cite{shchesnovich2026}
\begin{equation}
\rho_{\mathrm{aux}}
=
\rho^{\otimes(d-2)} .
\end{equation}
The detailed derivation for this independent-photon model is
given in Appendix~\ref{app:independent_ancillas}, yielding
\begin{align}
F_d^{\mathrm{ind}}
&=
\frac{1+P_2}{d}
+\frac{4}{d^2}
\sum_{\ell=1}^{K-1}(K-\ell)
\left(P_{\ell+1}^2+P_{2\ell+2}\right).
\label{eq:app_qft_result}
\end{align}

To make a concrete comparison between the two fidelities, we specify a family of Schmidt spectra and fix the second-order moment $P_2$ as a common reference. As an example, we adopt the geometric Schmidt spectrum
\begin{equation*}
\lambda_n=(1-l)l^n
\end{equation*}
with $ 0 \le l < 1$ and $ n = 0,1,2,...$. This illustrative spectrum follows from an ideal symmetric double-Gaussian biphoton JSA \cite{Fedorov_2009}, where $l$ controls the decay of the Schmidt-mode occupation probabilities. Using Eq.~\eqref{high}, the higher-order moments are
\begin{equation*}
P_m=\sum_n\lambda_n^m
=\frac{(1-l)^m}{1-l^m}.
\end{equation*}
We set the second-order moment to a chosen value and select $l$ accordingly, using $P_2=0.9=(1-l)^2/(1-l^2)$.

\begin{figure}[tb]
\includegraphics[width=\columnwidth]{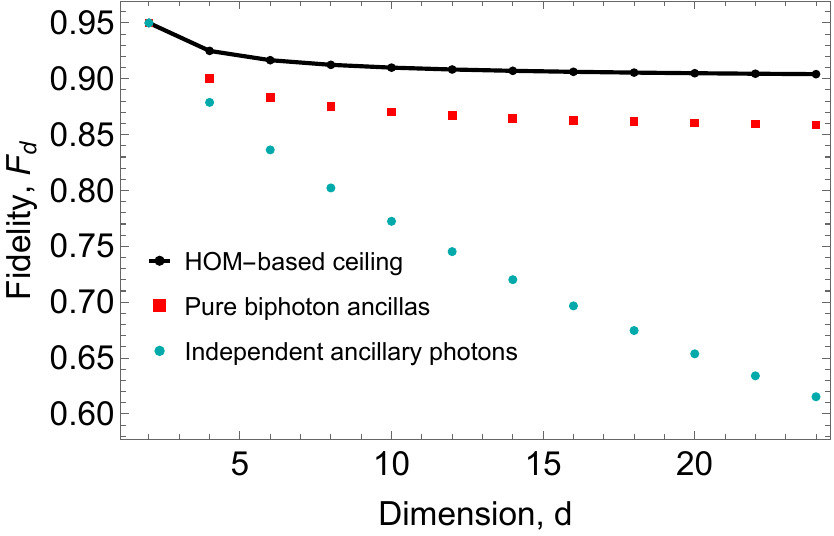}
\caption{Comparison of the HOM-based fidelity ceiling (black) with the exact heralded fidelities for pure biphoton ancillas (red) and independent
ancillary photons (cyan), across even dimensions $d$. The exact expressions are evaluated at a fixed second-order moment of $P_2=0.9$, assuming a geometric Schmidt spectrum for the eigenvalues $\lambda_n$. The bound is considerably looser than the ancilla-state-dependent results.}
\label{fig:bounds}
\end{figure}

Figure~\ref{fig:bounds} compares the exact fidelities of the two ancillary frequency-state models with the HOM-only bound from Eq.~\eqref{bound}. The gap between the upper bound in Eq.~\eqref{bound} and the exact fidelities grows with $d$, showing that pairwise HOM visibility alone does not capture the higher-order multiphoton overlaps that govern $F_d$. The pure-pair curve remains above the independent-photon curve because the two models retain different ancillary correlations, despite having the same single-photon spectrum. For the chosen mixed spectrum, $F_d^{\mathrm{pair}}\to P_3\simeq0.8504$.

For the ideal, lossless implementations and heralding conventions compared in Ref.~\cite{Baghdasaryan2025}, the QFT-based analyzer offers
a higher success probability than the modular architecture for large dimensions $d$. The conditional fidelity, however, depends on the unresolved state of the ancillary photons produced by a single quantum emitter: if they behave as independent, chain-ordered photons with the same reduced state $\rho$, the fidelity decreases compared to pure biphoton ancillas for $d>2$ and mixed $\rho$. The preferred implementation consequently depends on the available ancillary resources and whether the application prioritizes successful heralding or the quality of the heralded state.

\section{Conclusion}
In this work, we analyzed the extent to which an HOM measurement can determine the quality of a remotely heralded state produced by entanglement swapping. For qubit protocols, this connection is direct. When the logical and unresolved degrees of freedom factorize and experimental imperfections, such as imperfect input entangled states and accidental coincidences, are absent, the two-photon HOM visibility strictly determines the magnitude of the heralded state's off-diagonal coherence. Under these conditions, the concurrence and polarization-correlation visibility coincide with HOM visibility, $C=V_P=V_{\mathrm{HOM}}$, while the fidelity satisfies $F_{\Psi^-}=(1+V_{\mathrm{HOM}})/2$.

In experiments, however, the imperfections can reduce the remote-state quality below these ideal relations. For the CW experiment of Ref. \cite{Tsujimoto2018}, the time-resolved model of Ref. \cite{Baghdasaryan2026} combined with the supplied source/background corrections accounts for the observed window-dependent decrease in correlation visibility. The analysis shows that reduced HOM interference is the dominant contribution to the observed decrease in polarization-correlation visibility as the coincidence window increases.

The situation changes in high-dimensional, ancilla-assisted entanglement swapping. A two-photon HOM
measurement still provides an upper bound on the swapped-state fidelity $ F_d\leq(1+(d-1)\,V_\mathrm{HOM})/d$, but it no longer determines the fidelity uniquely.

As the dimension increases, higher-order coherences associated with moments
$P_m=\operatorname{Tr}(\rho^m)$ become increasingly relevant, and the HOM-only bound can therefore become increasingly loose. The analytical fidelity expressions show this behavior for pure biphoton and
independent-photon ancillary unresolved states. With matched spectral source states, the two ideal analyzers Refs.~\cite{Bharos2025,Baghdasaryan2025} give the same conditional fidelity.

\begin{acknowledgments}
The authors acknowledge support by the Carl-Zeiss-Stiftung within the
Carl-Zeiss-Stiftung Center for Quantum Photonics (CZS QPhoton) under
project ID~P2021-00-019, and by the German Federal Ministry of
Research, Technology and Space (BMFTR) within the QuNET and BasiQ projects. We also thank Yoshiaki Tsujimoto for
helpful discussions and for providing the experimental data.
\end{acknowledgments}

\section*{AI Use Disclosure}
Large language models from OpenAI (e.g., GPT-6) and Google
(Gemini 4) were used to check the correctness of analytical derivations, improve grammar and clarity, and refine the schematic illustration in Fig.~\ref{fig:exchange_moments}. The authors take responsibility for the final results and text.
\newpage

\appendix
\newpage

\section{HOM visibility in the CW regime}
\label{app:cw_finite_window}

To calculate the HOM visibility for the CW experiment of
Ref.~\cite{Tsujimoto2018}, we use the time-resolved interference
model developed in Ref.~\cite{Baghdasaryan2026}. We again consider two independent sources with effective joint spectral amplitudes
$J_{12}$ and $J_{34}$, whose photons in modes $2$ and $3$
interfere at a balanced BS. For a monochromatic CW pump, energy conservation fixes the sum of the two frequencies within each pair. Each biphoton state can therefore be written
in terms of a single spectral variable,
\begin{equation*}
\ket{\Psi}_{kl}\propto\int d\Omega\, J_{kl}(\Omega)\,
a^\dagger_{k}(\bar\omega_k\pm\Omega)\,a^\dagger_{l}(\bar\omega_l\mp\Omega)\ket{\mathrm{vac}},
\end{equation*}
where $\bar\omega_{k}$ and $\bar\omega_{l}$ are the central frequencies, the upper signs apply to $(k,l)=(1,2)$ and the lower signs to $(k,l)=(3,4)$ so that both interfering photons $2$ and $3$ carry detuning $-\Omega$ around the matched central frequency $\bar\omega_2=\bar\omega_3$, and the one-argument amplitude $J_{kl}(\Omega)$ contains the phase-matching function and the spectral filters of the pair $(k,l)$ \cite{PhysRevA.106.063711,Baghdasaryan2026}. Here, we model $J_{kl}(\Omega)$ as a rectangular joint spectral amplitude whose widths are fixed to reproduce the measured intrinsic two-photon coherence-time FWHMs.

We use the same coincidence-window width $\tau_w$ for channels
$2$, $3$, and $4$. Their window centers are denoted by
$\tau_2$, $\tau_3$, and $\tau_4$, while $\tau_1$ denotes the
trigger time. Up to an overall factor common to all delay
settings, the four-photon coincidence probability is
\begin{widetext}
\begin{align}
\mathcal{P}(\tau_w,\tau_1,\tau_2,\tau_3,\tau_4)
\propto{}&
\iiiint d\Omega_1\,d\Omega_2\,d\Omega_3\,d\Omega_4\,
\tau_w\,
\sinc\!\left[
\frac{\tau_w}{2}(\Omega_4-\Omega_3)
\right]
\nonumber\times
J_{12}(\Omega_1)J_{12}^{*}(\Omega_2)
J_{34}(\Omega_3)J_{34}^{*}(\Omega_4)
\nonumber\\
&\times
g_{F,1}(\Omega_2-\Omega_1)
g_{F,4}(\Omega_4-\Omega_3)
e^{i\tau_1(\Omega_2-\Omega_1)}
e^{i\tau_4(\Omega_4-\Omega_3)}
\nonumber\\
&\times\Bigl[
\phi_2(\Omega_1,\Omega_2,\tau_2)
\phi_3(\Omega_3,\Omega_4,\tau_3)
+
\phi_2(\Omega_3,\Omega_4,\tau_2)
\phi_3(\Omega_1,\Omega_2,\tau_3)
\nonumber\\
&\qquad-
\phi_2(\Omega_3,\Omega_2,\tau_2)
\phi_3(\Omega_1,\Omega_4,\tau_3)
-
\phi_2(\Omega_1,\Omega_4,\tau_2)
\phi_3(\Omega_3,\Omega_2,\tau_3)
\Bigr].
\label{HOMmain}
\end{align}
\end{widetext}
Here,
\begin{align}
\phi_i(\Omega_1,\Omega_2,\tau)
={}&\tau_w\,
\sinc\!\left[
\frac{\tau_w}{2}(\Omega_1-\Omega_2)
\right]
\nonumber\\
&\times g_{F,i}(\Omega_1-\Omega_2)
e^{i\tau(\Omega_1-\Omega_2)},
\label{eq:CW_gate}
\end{align}
where $g_{F,i}$ is proportional to the Fourier transform of the
detector timing-response function, $g_{F,i}(\Omega)=\exp[-\sigma_i^2\Omega^2/2]$ with $\sigma_i=85\,\mathrm{ps}/[2\sqrt{2\ln2}]$. The sinc functions result
from integration over the finite coincidence windows, $[-\tau_w/2,\tau_w/2]$. 

The noninterfering reference must include both the
transmitted--transmitted and reflected--reflected contributions \cite{sabine}.
We obtain these by shifting channels $2$ and $4$ together in one
reference scan, and channels $3$ and $4$ together in the other,
while keeping the trigger time fixed. Thus,
\begin{align}
\mathcal P_{\mathrm{ref}}(\tau_w)
=\lim_{\Delta\rightarrow\infty}\Bigl[
&\mathcal P(\tau_w,0,\Delta,0,\Delta)
\nonumber\\
+{}&\mathcal P(\tau_w,0,0,\Delta,\Delta)
\Bigr],
\label{eq:CW_reference}
\end{align}
and the HOM visibility is
\begin{equation}
V_{\mathrm{HOM}}(\tau_w)
=
1-
\frac{\mathcal P(\tau_w,0,0,0,0)}
     {\mathcal P_{\mathrm{ref}}(\tau_w)}.
\label{eq:CW_visibility_definition}
\end{equation}
The limit in Eq.~\eqref{eq:CW_reference} is taken at fixed
$\tau_w$. For a finite displacement, $\Delta$ must be much larger
than the coherence time of the sources \cite{sabine}.

Here, we consider the theoretical limit $\Delta\rightarrow\infty$
to simplify the HOM-visibility expression. After introducing the
appropriate frequency-difference variable $\Omega$, the
delay-dependent contributions contain integrals of the form
\begin{equation*}
\int d\Omega\, f(\Omega)e^{i\Delta\Omega}.
\end{equation*}
According to the Riemann--Lebesgue lemma
\cite{rudin1976principles}, this integral vanishes as
$\Delta\rightarrow\infty$, provided that $f(\Omega)$ is integrable.
Consequently, the oscillatory exchange contributions vanish in the
reference configuration, leaving only the two direct contributions.

For compactness, we write
$\phi_i(\Omega_a,\Omega_b)
\equiv\phi_i(\Omega_a,\Omega_b,0)$,
$d\boldsymbol{\Omega}
\equiv d\Omega_1\,d\Omega_2\,d\Omega_3\,d\Omega_4$, and define
\begin{align}
W(\boldsymbol{\Omega})
={}&
\tau_w\,
\sinc\!\left[
\frac{\tau_w}{2}(\Omega_4-\Omega_3)
\right]
\nonumber\\
&\times
J_{12}(\Omega_1)J_{12}^{*}(\Omega_2)
J_{34}(\Omega_3)J_{34}^{*}(\Omega_4)
\nonumber\\
&\times
g_{F,1}(\Omega_2-\Omega_1)
g_{F,4}(\Omega_4-\Omega_3).
\end{align}
Substituting the zero-delay coincidence probability and the
noninterfering reference probability into
Eq.~\eqref{eq:CW_visibility_definition}, the HOM visibility becomes
\begin{widetext}
\begin{equation}
V_{\mathrm{HOM}}(\tau_w)
=
\frac{
\displaystyle
\int d\boldsymbol{\Omega}\,
W(\boldsymbol{\Omega})
\left[
\phi_2(\Omega_3,\Omega_2)
\phi_3(\Omega_1,\Omega_4)
+
\phi_2(\Omega_1,\Omega_4)
\phi_3(\Omega_3,\Omega_2)
\right]
}{
\displaystyle
\int d\boldsymbol{\Omega}\,
W(\boldsymbol{\Omega})
\left[
\phi_2(\Omega_1,\Omega_2)
\phi_3(\Omega_3,\Omega_4)
+
\phi_2(\Omega_3,\Omega_4)
\phi_3(\Omega_1,\Omega_2)
\right]
}.
\label{eq:CW_HOM_visibility}
\end{equation}
\end{widetext}
The numerator therefore contains the two exchange contributions
responsible for HOM interference, whereas the denominator contains
the two direct contributions that determine the non-interfering
coincidence level.

\section{Fidelity from frequency matching}
\label{app:general_frequency_matching}
\subsection{Initial and target states}
We derive the fidelity for the modular entanglement-swapping scheme
of Ref.~\cite{Baghdasaryan2025} in an even logical dimension $d=2K$. Although a large language model suggested a shorter, more abstract derivation, we kept here the longer derivation because explicitly tracking how the joint spectral amplitudes transform under the relative frequency permutations between heralding alternatives is much more intuitive for us.

Different pair emissions are assumed to be independent, and the
logical and spectral degrees of freedom factorize within each source.
All pair sources emit the same normalized pure JSA $J$ with exchange symmetry $J(\omega,\omega^{\prime})=J(\omega^{\prime},\omega)$.

The derivation uses three structural properties of the modular
scheme. First, the initial primary sources are $d$-dimensional logical
Bell states,
\begin{equation}
\ket{\psi_I^{(d)}}_{12}\otimes\ket{\psi_I^{(d)}}_{34},
\label{eq:mod_primary}
\end{equation}
where
\begin{equation*}
    \ket{\psi_I^{(d)}}_{mn}
=\frac{1}{\sqrt d}\sum_{k=1}^{d}\ket{k,k}_{mn}.
\end{equation*}
Photons $1$ and $4$ remain remote, whereas photons $2$ and $3$
enter the Bell-state analyzer and are called the primary analyzer photons.

Second, the analyzer receives $K-1=(d-2)/2$ ancillary pairs
with logical Bell states
\begin{equation*}
\ket{\psi_{A_j}}
=\frac{\ket{2j-1,2j}+\ket{2j+1,2j+2}}{\sqrt2},
\end{equation*}
where $j=1,\ldots,K-1$.
Grouping the logical modes into sectors,
\begin{equation*}
B_j=\{2j-1,2j\},\qquad j=1,\ldots,K,
\end{equation*}
we see that the $j$-th ancillary pair $A_j$ can occupy either the logical modes $B_j$ or $B_{j+1}$.

Third, successful $d$-dimensional swapping is heralded by a
selected $d$-photon coincidence event in which exactly one
photon is detected in each of the $d$ logical modes. In the modular scheme, there are only four such detection patterns, which lead to successful $d$-dimensional entanglement swapping~\cite{Baghdasaryan2025}. The heralded ideal state is
\begin{equation}
\ket{\Psi_{\mathrm{tar}}}
=\frac1{\sqrt d}\sum_{q=1}^K\alpha_q
\bigl(\ket {q}_{14}-\ket{\bar q}_{14}\bigr),
\qquad |\alpha_q|=1,
\label{eq:mod_target}
\end{equation}
where we denoted the two remote logical components in
sector $q$ by
\begin{equation*}
\ket q_{14}\equiv\ket{2q-1,2q}_{14},
\qquad
\ket{\bar q}_{14}\equiv\ket{2q,2q-1}_{14}.
\end{equation*}
The bar denotes the reversed logical ordering. 
Here the phases $\alpha_q$ are fixed by the optical network,
ancillary states, and selected record.

\subsection{Source frequencies and logical assignments}

We label the primary pair frequencies by $(\omega_1,\omega_2)$
and $(\omega_3,\omega_4)$. For ancillary pair $A_j$, define
\begin{equation*}
x_j=\omega_{2j+3},\qquad y_j=\omega_{2j+4},
\qquad j=1,\ldots,K-1.
\end{equation*}
The complete source spectral amplitude is
\begin{equation*}
\mathcal J(\boldsymbol\omega)
=J(\omega_1,\omega_2)J(\omega_3,\omega_4)
\prod_{j=1}^{K-1}J(x_j,y_j).
\end{equation*}
Here $\boldsymbol\omega=(\omega_1,\ldots,\omega_{d+2})$
contains all source frequencies, and
\begin{equation*}
d\boldsymbol\omega
=\prod_{m=1}^{d+2}d\omega_m
=\left(\prod_{m=1}^{4}d\omega_m\right)
\prod_{j=1}^{K-1}dx_j\,dy_j.
\end{equation*}

Consider the remote component $\ket q_{14}=\ket{2q-1,2q}_{14}$ of the target state.
The correlations in Eq.~\eqref{eq:mod_primary} place primary
analyzer photons $2$ and $3$ in logical modes $2q-1$ and $2q$,
carrying frequencies $\omega_2$ and $\omega_3$, respectively.
This follows because the primary state contains only terms of the form
$\ket{k}_1\ket{k}_2\ket{l}_3\ket{l}_4$, so fixing the remote modes of
photons $1$ and $4$ simultaneously fixes the logical modes of photons $2$ and $3$. In the case of the remote component $\ket{q}_{14}$, the primary analyzer photons therefore fill sector $B_q=\{2q-1,2q\}$. Since the accepted
$d$-photon coincidence contains every logical mode exactly once, each sector other than $B_q$ must be supplied by exactly one ancillary pair. These requirements uniquely fix the assignments. Each logical term of ancillary pair $A_j$ fills one complete
sector, either $B_j$ or $B_{j+1}$. Since the primary photons already fill $B_q$, the neighboring
ancillary pairs must occupy their other available sectors.
Repeating this argument fixes all remaining assignments.
\begin{equation*}
A_j\longrightarrow
\begin{cases}
B_j,&j<q,\\
B_{j+1},&j\geq q.
\end{cases}
\end{equation*}

Knowing which source photon occupies each logical mode also
determines the associated source-frequency variable.
For the remote component $\ket q$, sector $B_j$ is supplied
by ancillary pair $A_j$ when $j<q$, by the primary photons
when $j=q$, and by ancillary pair $A_{j-1}$ when $j>q$.
The corresponding frequency assignments are therefore
\begin{equation}
B_j\longleftrightarrow
\begin{cases}
(x_j,y_j),&j<q,\\[1mm]
(\omega_2,\omega_3),&j=q,\\[1mm]
(x_{j-1},y_{j-1}),&j>q.
\end{cases}
\label{eq:click_assignment}
\end{equation}
Within each frequency pair, the first and second entries
correspond to logical modes $2j-1$ and $2j$, respectively.
For $\ket{\bar q}$, the middle row becomes
$(\omega_3,\omega_2)$ and all ancillary assignments remain
unchanged.

\subsection{Spectral overlap and the relative permutation}
Consider the coherence between the remote components
$\ket q$ and $\ket r$ of the target state in
Eq.~\eqref{eq:mod_target}. Both alternatives have the same source amplitude
$\mathcal J$, but assign its source photons differently to the
detected logical modes. The off-diagonal coherence between these two alternatives is given by the spectral overlap 
\begin{equation}
\Lambda_{q,r}
=
\int d\boldsymbol\omega\,
\mathcal J(\boldsymbol\omega)
\mathcal J^*\!\left(\boldsymbol\omega^{\prime}\right),\label{jsa}
\end{equation}
where $\boldsymbol\omega^{\prime}=\pi_{q,r}(\boldsymbol\omega)$ represents a permutation of the frequency arguments of the
conjugate amplitude according to the assignments in
Eq.~\eqref{eq:click_assignment}. The remote spectral trace identifies
$\omega'_1=\omega_1$ and $\omega'_4=\omega_4$,
while the remaining arguments are permuted according to
the detected-mode assignments. For identical
alternatives, the permutation is the identity and normalization
gives $\Lambda_{q,q}=1$.

\paragraph{Two alternatives within the same sector.}
For $\ket q$ and $\ket{\bar q}$, the ancillary assignments
are identical and only the primary assignments differ.
Matching the two clicks in $B_q$ gives
\begin{equation*}
\begin{aligned}
(\omega'_2,\omega'_3)&=(\omega_3,\omega_2),\\
(x'_j,y'_j)&=(x_j,y_j).
\end{aligned}
\end{equation*}
The relative permutation therefore exchanges the two primary
analyzer frequencies. Each ancillary pair contributes
$\iint dx_j\,dy_j\,|J(x_j,y_j)|^2=1$, leaving
\begin{align*}
\Lambda_{q,\bar q}
&=\int\prod_{m=1}^{4}d\omega_m\,
J(\omega_1,\omega_2)J(\omega_3,\omega_4)
\nonumber\\
&\quad\times
J^*(\omega_1,\omega_3)J^*(\omega_2,\omega_4)
\nonumber\\
&=\iint d\omega_2\,d\omega_3\,
\rho(\omega_2,\omega_3)\rho(\omega_3,\omega_2)
\nonumber\\
&=\operatorname{Tr}(\rho^2)=P_2,
\end{align*}
where we used the symmetry of $J$. The same-sector coherence is
therefore the usual two-source exchange overlap.

\paragraph{Two alternatives in different sectors.}
Compare alternatives $q$ and $r$, with $q<r$. To determine
$\pi_{q,r}$, we use Eq.~\eqref{eq:click_assignment} to match
the frequencies assigned to each detected logical mode, i.e., the assignment of primed frequencies of the alternative $r$ compared to $q$. In alternative $r$, the primary analyzer photons occupy
sector $B_r$. In alternative $q$, ancillary pair $A_{r-1}$
fills this sector with frequencies $(x_{r-1},y_{r-1})$ due to $q<r$ and Eq.~\eqref{eq:click_assignment}.
Matching the frequencies in $B_r$ therefore gives
$(\omega'_2,\omega'_3)=(x_{r-1},y_{r-1})$.

Conversely, sector $B_q$ is filled by the primary photons
in the alternative $q$ and by ancillary pair $A_q$ in
the alternative $r$. Hence
$(x'_q,y'_q)=(\omega_2,\omega_3)$. For the intermediate sectors, $q<j<r$,
Eq.~\eqref{eq:click_assignment} assigns ancillary pair
$A_{j-1}$ to $B_j$ in alternative $q$, but pair $A_j$
to the same sector in alternative $r$. Thus
$(x'_j,y'_j)=(x_{j-1},y_{j-1})$.
The assignments coincide in all sectors outside
$B_q,\ldots,B_r$. Collecting these relations, we obtain
\begin{align}
(\omega'_2,\omega'_3)
&=(x_{r-1},y_{r-1}),
\nonumber\\
(x'_j,y'_j)
&=
\begin{cases}
(x_j,y_j),&j<q\ \text{or}\ j\geq r,\\[1mm]
(\omega_2,\omega_3),&j=q,\\[1mm]
(x_{j-1},y_{j-1}),&q<j<r.
\end{cases}
\label{eq:fm_cross_permutation}
\end{align}

Applying Eq.~\eqref{eq:fm_cross_permutation} to the ancillary
part of the conjugate amplitude gives
\begin{align*}
\prod_{j=1}^{K-1}J^*(x'_j,y'_j)
\longrightarrow{}
J^*(\omega_2,\omega_3)
\prod_{j=1}^{q-1}J^*(x_j,y_j)
\nonumber\\
\times
\prod_{j=q+1}^{r-1}J^*(x_{j-1},y_{j-1})
\nonumber
\prod_{j=r}^{K-1}J^*(x_j,y_j)
\nonumber\\
={}J^*(\omega_2,\omega_3)
\prod_{\substack{j=1\\j\neq r-1}}^{K-1}J^*(x_j,y_j).
\end{align*}
As we can see after combining the products, the ancillary part of the conjugate amplitude contains every ancillary index except $r-1$.

The complete permuted conjugate amplitude is
\begin{align*}
\mathcal J^*\!\left(\pi_{q,r}(\boldsymbol\omega)\right)
={}&J^*(\omega_1,x_{r-1})J^*(y_{r-1},\omega_4)\\
&\times J^*(\omega_2,\omega_3)
\prod_{\substack{j=1\\j\neq r-1}}^{K-1}J^*(x_j,y_j).
\end{align*}
Multiplication by $\mathcal J(\boldsymbol\omega)$ produces
$K-2$ factors $|J(x_j,y_j)|^2$, each of which integrates
to one. After these integrations, only the two primary sources and
ancillary pair $A_{r-1}$ contribute nontrivially:
\begin{align}
\Lambda_{q,r}
&=\int dx_{r-1}\,dy_{r-1}\,
\prod_{m=1}^{4}d\omega_m
\nonumber\\
&\quad\times
J(\omega_1,\omega_2)J(\omega_3,\omega_4)
J(x_{r-1},y_{r-1})
\nonumber\\
&\quad\times
J^*(\omega_1,x_{r-1})J^*(y_{r-1},\omega_4)
J^*(\omega_2,\omega_3).
\label{eq:fm_cross_exchange}
\end{align}
Using the symmetry of $J$, the integrations over
$\omega_1$, $\omega_3$, and $y_{r-1}$ give, respectively,
$\rho(\omega_2,x_{r-1})$, $\rho(\omega_4,\omega_2)$,
and $\rho(x_{r-1},\omega_4)$. Hence
\begin{align*}
\Lambda_{q,r}
&=\iiint d\omega_2\,dx_{r-1}\,d\omega_4\\
&\quad\times
\rho(\omega_2,x_{r-1})
\rho(x_{r-1},\omega_4)
\rho(\omega_4,\omega_2)\\
&=\operatorname{Tr}(\rho^3)=P_3.
\end{align*}
Thus the cross-sector overlap equals $P_3$ for every $q<r$,
independently of the separation between the sectors.

Reversing the primary-photon ordering in alternative $q$
exchanges the arguments of $J^*(\omega_2,\omega_3)$ in
Eq.~\eqref{eq:fm_cross_exchange}. Reversing the ordering in
alternative $r$ gives the same integral after interchanging
$x_{r-1}$ and $y_{r-1}$. Both operations leave the overlap
unchanged because $J$ is exchange symmetric. Thus, for $q<r$,
\begin{equation*}
\Lambda_{q,r}
=\Lambda_{\bar q,r}
=\Lambda_{q,\bar r}
=\Lambda_{\bar q,\bar r}
=P_3.
\end{equation*}
The case $q>r$ follows by complex conjugation. Hence every
cross-sector coherence equals $P_3$, independently of the
sector separation.

Labeling all $d$ target alternatives by
$\mu,\nu\in\{1,\bar 1,\ldots,K,\bar K\}$ as in
Eq.~\eqref{eq:general_reduced_logical_state}, the three possible
relations between two alternatives give
\begin{equation*}
\Lambda_{\mu\nu}=
\begin{cases}
1,&\mu=\nu,\\
P_2,&\mu\neq\nu\text{ in the same sector},\\
P_3,&\mu,\nu\text{ in different sectors}.
\end{cases}
\end{equation*}

There are $d$ diagonal contributions. Each of the $K=d/2$ sectors
contains two ordered off-diagonal terms, giving $d$ same-sector
contributions equal to $P_2$. The remaining $d(d-1)-d=d(d-2)$ ordered off-diagonal terms connect different sectors and contribute
$P_3$. Hence
\begin{align*}
F_d^{\mathrm{pair}}
=
\frac{1+P_2+(d-2)P_3}{d}
\end{align*}

For $d=2$, no ancillary pair and no cross-sector coherence are present,
and the expression reduces to
\begin{equation*}
F_2
=
\frac{1+P_2}{2}.
\end{equation*}

\section{Fidelity with independent ancillary photons}
\label{app:independent_ancillas}
The difference of the derivation for independent ancillary photons compared to Appendix \ref{app:general_frequency_matching} is the initial spectral state. Therefore, we can apply the same steps as in \ref{app:general_frequency_matching} and use the same notations. We start from the product
$\mathcal J(\boldsymbol\omega)\mathcal J^*(\boldsymbol\omega')$
introduced in the integral \eqref{jsa}. We first replace the ancillary two-photon unresolved state $\ket{J}\bra{J}$ by $\rho\otimes\rho$. In other words, the primary sources remain unchanged, but each ancillary pure-pair factor (the product of the real and complex conjugate part) is replaced by the density kernel of two independent photons:
\begin{equation*}
J(x_j,y_j)J^*(x'_j,y'_j)
\longrightarrow
\rho(x_j,x'_j)\rho(y_j,y'_j).
\end{equation*}

We retain the frequency assignments of
Eq.~\eqref{eq:click_assignment}. After tracing over the remote frequencies of photons $1$ and $4$, the joint spectral density kernel of the ancillary and  primary analyzer photons is
\begin{equation*}
\rho(\omega_2,\omega'_2)\rho(\omega_3,\omega'_3)
\prod_{j=1}^{K-1}
\rho(x_j,x'_j)\rho(y_j,y'_j).
\end{equation*}
The primed frequencies are matched exactly as in Appendix~\ref{app:general_frequency_matching}.
Unchanged assignments still contribute
$\int d\omega\,\rho(\omega,\omega)=1$.
Consequently, $\Lambda_{q,q}=1$, while exchanging the two
primary assignments within one sector gives
$\Lambda_{q,\bar q}=P_2$.

For different sectors $q<r$, set $\ell=r-q$.
Substitution of Eq.~\eqref{eq:fm_cross_permutation}
produces one closed chain involving
$\omega_2,x_q,\ldots,x_{r-1}$ and an identical, independent
chain involving $\omega_3,y_q,\ldots,y_{r-1}$. That is why, we can evaluate just one integral and take the square of it
\begin{align*}
\Lambda_{q,r}
&=\Biggl[
\int d\omega_2\prod_{j=q}^{r-1}dx_j\,
\rho(\omega_2,x_{r-1})\rho(x_q,\omega_2)
\nonumber\\
&\qquad\qquad\times
\prod_{j=q+1}^{r-1}\rho(x_j,x_{j-1})
\Biggr]^2
\nonumber\\
&=\bigl[\operatorname{Tr}(\rho^{\ell+1})\bigr]^2
=P_{\ell+1}^{\,2}.
\end{align*}

Reversing the primary ordering in one alternative exchanges
the boundary identifications of the two chains, joining
them into one chain containing $2\ell+2$ density kernels.
Reversing both orderings restores two separate chains.
Thus,
\begin{align}
\Lambda_{q,r}=\Lambda_{\bar q,\bar r}
&=P_{\ell+1}^{\,2},
\nonumber\\
\Lambda_{q,\bar r}=\Lambda_{\bar q,r}
&=\operatorname{Tr}(\rho^{2\ell+2})
=P_{2\ell+2}.
\label{eq:ind_cross_overlaps}
\end{align}

There are $d$ diagonal terms and $d$ ordered within-sector
coherences. At separation $\ell$, the $K-\ell$ unordered
sector pairs each contribute four ordered coherences of
each type in Eq.~\eqref{eq:ind_cross_overlaps}.
Equation~\eqref{eq:fidelity_gram} therefore gives
\begin{align*}
F_d^{\mathrm{ind}}
&=\frac{1+P_2}{d}
+\frac{4}{d^2}\sum_{\ell=1}^{K-1}(K-\ell)
\left(P_{\ell+1}^{\,2}+P_{2\ell+2}\right),
\end{align*}
which reproduces Eq.~\eqref{eq:app_qft_result}.
The same calculation applies to the modular analyzer
with independent ancillary spectral states and the
corresponding accepted assignments.

\newpage
\bibliographystyle{apsrev4-1}
\bibliography{bibliography.bib}   
\end{document}